\documentclass[twocolumn,
 superscriptaddress,
 floatfix,
 preprintnumbers,
 nofootinbib,
 amsmath,amssymb,
 aps,
 prl,
]{revtex4}
\usepackage{psfrag,slashed,cancel,array,graphicx,hyperref}
\usepackage{subfigure}
\usepackage[utf8]{inputenc}
\usepackage{mathtools}
\usepackage{mathrsfs}
\usepackage{multirow}
\usepackage{braket}
\usepackage{booktabs}
\usepackage[normalem]{ulem}
\usepackage{pdfpages}
\usepackage{siunitx}
\hypersetup{pdftitle={},pdfcreator={},linkcolor=[rgb]{0.15,0.35,0.75},colorlinks=true,citecolor=[rgb]{0.675,0,0.2},urlcolor=[rgb]{0.15,0.35,0.65}}

\allowdisplaybreaks

\begin{document}

\title{Di-hadron pair invariant-mass distributions in  $e^+e^-$ annihilation at NNLO in QCD}

\author{Tobias Bruschke}
\email{tobias.bruschke@desy.de}
\affiliation{II. Institute for Theoretical Physics, Hamburg University, 
D-22761 Hamburg, Germany}
\author{Levente Fek\'esh\'azy}
\email{levente.fekeshazy@desy.de}
\affiliation{II. Institute for Theoretical Physics, Hamburg University, 
D-22761 Hamburg, Germany}
\affiliation{Institute for Theoretical Physics, ELTE E\"otv\"os Lor\'and University,
Budapest, Hungary} 
\author{Saurav Goyal}
\email{saurav.goyal@fsu.edu}
\affiliation{Physics Department, Florida State University, Tallahassee, Florida 32306-4350, USA}
\author{Sven-Olaf~Moch}
\email{sven-olaf.moch@desy.de}
\affiliation{II. Institute for Theoretical Physics, Hamburg University, 
D-22761 Hamburg, Germany}
\author{Vaibhav Pathak}
\email{vaibhavp@imsc.res.in}
\affiliation{The Institute of Mathematical Sciences,  A CI of Homi Bhabha National Institute, Taramani, 600113 Chennai, India}
\affiliation{
Instituto de F\'{\i}sica Corpuscular, 
Universitat de Val\`encia - 
CSIC,
E-46980 Paterna, Valencia, Spain}
\author{V. Ravindran}
\email{ravindra@imsc.res.in}
\affiliation{The Institute of Mathematical Sciences,  A CI of Homi Bhabha National Institute, Taramani, 600113 Chennai, India}
\author{Francesco Ventola}
\email{francesco.ventola@desy.de}
\affiliation{II. Institute for Theoretical Physics, Hamburg University, 
D-22761 Hamburg, Germany}

\date{\today}

\begin{abstract}
We present the complete next-to-next-to-leading order (NNLO) QCD corrections to di-hadron production in electron-positron annihilation, differential in the energy of one hadron, the pair invariant-mass, and the polar angle. 
For pair invariant-masses well above the hadronic scale, the cross section factorizes into partonic coefficient functions and two single-hadron fragmentation functions.
We calculate the coefficient functions using two complementary approaches: a direct calculation and a novel method based on crossing symmetry with semi-inclusive deep-inelastic scattering. The latter provides a framework that can be extended to a broader class of differential observables. Our results yield, for the first time at NNLO, the separate transverse and longitudinal contributions to the cross section. We compare our predictions with Belle measurements of $\pi$ and $K$ production, finding good agreement and a substantial reduction in theoretical uncertainties.
\end{abstract}

\maketitle

Electron-positron ($e^+e^-$) annihilation provides a particularly clean environment for the determination of fragmentation functions (FFs), which describe the nonperturbative transition of quarks and gluons into observed hadrons. 
In the absence of initial-state hadrons, the cross sections are free from parton distribution functions (PDFs) and can be factorized into perturbatively calculable coefficient functions (CFs) convoluted with universal FFs. 
Combined with deep-inelastic $ep$ scattering (DIS) and measurements in $pp$-scattering at  hadron-colliders, they provide the foundation for global FF determinations~\cite{Metz:2016swz,ParticleDataGroup:2026mpi}.
The CFs for single-inclusive annihilation (SIA), $e^+e^-\to H+X$, and the time-like splitting functions are known up to next-to-next-to-leading order (NNLO) in QCD, and the former since recently to N$^3$LO~\cite{Rijken:1996vr,Rijken:1996npa,Rijken:1996ns,Mitov:2006wy,Mitov:2006ic,Moch:2007tx,Almasy:2011eq,Chen:2020uvt,He:2025hin}. 
These results are closely related to their space-like counterparts in inclusive DIS through crossing symmetry and analytic continuation~\cite{Drell:1969jm,Drell:1970ann}.
This connection has provided a powerful means of obtaining higher-order time-like results from corresponding space-like calculations, cf.~\cite{Stratmann:1996hn,Blumlein:2000DLY}.

We exploit this relation to derive the complete NNLO QCD corrections to di-hadron production, $e^+e^-\to H_1+H_2+X$, by crossing the corresponding semi-inclusive DIS (SIDIS) results~\cite{Goyal:2023zdi,Bonino:2024qbh,Goyal:2024tmo,Bonino:2024wgg,Goyal:2024emo,Goyal:2025bzf,Goyal:2025qyu,Bonino:2025tnf,Bonino:2025qta,Bonino:2025bqa,Goyal:2026ccx}. We complement this approach with an independent direct calculation.
Beyond providing precise predictions for di-hadron production, our approach establishes a systematic framework for transferring perturbative QCD results between $e^+e^-$, $ep$ and Drell-Yan in $pp$ scattering. 
By exploiting crossing symmetry and identifying the corresponding kinematic variables, it enables existing calculations to be reused in different scattering channels, opening up new possibilities for higher-order predictions across a broad range of differential observables.

We consider di-hadron production differential in the energy of one hadron and the pair invariant-mass, in the region where the latter is perturbative. In this regime, the cross section factorizes entirely in terms of single-hadron FFs~\cite{Zhou:2011DiFF}. This differs from the cross section differential in both hadron energy fractions, recently computed at NNLO in~\cite{Chen:2026DiH}, which also receives contributions from nonperturbative dihadron FFs (DiFFs)~\cite{Konishi:1978yx,Sukhatme:1980vs,Bianconi:1999cd,Bacchetta:2002ux,deFlorian:2003cg,Majumder:2004wh}. These describe the fragmentation of a single parent parton into two identified hadrons. Back-to-back hadron pairs have been measured by Belle, BaBar, and BESIII, mainly to study azimuthal asymmetries sensitive to the Collins function~\cite{Belle:2005dmx,Belle:2008fdv,BaBar:2013jdt,BESIII:2015fyw}. The unpolarized di-hadron cross section has also been measured by Belle~\cite{Belle:2020AEMP}, using, among others, the kinematic parametrization adopted here.

We consider the process $l^{-}(k_l) + l^{+}(k'_l) \rightarrow \gamma^* \rightarrow H_1(P_1) + H_2(P_2) + X$, with $q = k_l + k'_l$ and $s = Q^2 = q^2 > 0$.
In the $\gamma^*$ rest frame, $E_i$ denotes the energy of $H_i$ ($i=1,2$), $\theta_{12}$ the opening angle between the two identified
hadrons, and $\theta$ the angle between $H_1$ and the incoming $l^-$.

We adopt the scaling variables introduced in~\cite{Altarelli:1979kv} (hereafter AEMP), which were also employed in the Belle measurements~\cite{Belle:2020AEMP}, and introduce the polar-angle variable $y$:
\begin{align}
  x &= \frac{2P_1\cdot q}{Q^2} = \frac{2E_1}{Q},
  \qquad
  z = \frac{P_1\cdot P_2}{P_1\cdot q}
  \simeq \frac{E_2}{Q}(1-\cos\theta_{12})\, , \nonumber \\
  y &= \frac{P_1\cdot k_l}{P_1\cdot q}
  \simeq \frac{1-\cos\theta}{2}\, .
  \label{eq:AEMP}
\end{align}
We neglect lepton masses and use $\simeq$ to indicate that hadron-mass ($M_i$) corrections are neglected in the ultrarelativistic limit $E_i\gg M_i$.
The energy fraction $x$ coincides with the usual SIA scaling variable. 
In massless kinematics, the physical ranges are $0<x\leq 1$ and $0\leq y,z\leq 1$.
At fixed $Q^2$, the hadronic kinematics is described by three independent invariants, $P_1\cdot q$, $P_2\cdot q$, and $P_1\cdot P_2$.
Our parametrization resolves the first and third invariants, in contrast to~\cite{Chen:2026DiH}, which resolves the first two, corresponding to different projections of the di-hadron cross section.
We consider hadron pairs originating from perturbatively resolved partons and restrict ourselves to the region $M_{12}^2\gg\Lambda_{\rm QCD}^2$, where $M_{12}$ denotes the invariant mass of the di-hadron system.
The AEMP parametrization allows this region to be directly isolated through the relation $M_{12}^2\simeq Q^2xz$, without requiring independent nonperturbative DiFFs at leading power~\cite{Zhou:2011DiFF}.

For single-photon exchange, the normalized cross section reads
\begin{equation}
  \frac{1}{\sigma_0}
  \frac{d^3\sigma_{e^+e^-}}{dx\,dy\,dz}
  =
  \frac{3x}{2Q^2}
  L^{\mu\nu}(k_l,k'_l)\,
  W_{\mu\nu}(q,P_1,P_2)\, ,
\end{equation}
where $L^{\mu\nu} = k_l^\mu k_l^{\prime\nu} + k_l^{\prime\mu}k_l^\nu - Q^2g^{\mu\nu}/2$.
The transverse and longitudinal structure functions (SFs), $F_T$ and $F_L$, are extracted using the corresponding projectors,
\begin{equation}
  \widetilde P_T^{\mu\nu}
  =
  \frac{-1}{d-2} \left(
    xg^{\mu\nu}
    +\frac{4 P_1^\mu P_1^\nu}{xQ^2}
  \right)\, ,
  \,\,\,
  \widetilde P_L^{\mu\nu}
  =
  \frac{2 P_1^\mu P_1^\nu}{xQ^2}\, .
\end{equation}
After integration over the unmeasured hadronic variables, 
the hadronic tensor 
takes the form
\begin{equation}
  xW_{\mu\nu} = F_T \left(-g^{\mu\nu}+\frac{q^\mu q^\nu}{Q^2}\right) +(2F_L-F_T)n_\mu n_\nu\, ,
\end{equation}
where the unit spacelike vector $n^\mu=\left(2P_1^\mu/x-q^\mu\right)/Q$ points along $H_1$ in the $\gamma^*$ rest frame.
Contracting the leptonic and hadronic tensors gives the triple-differential cross section in $x$, $z$, and $\cos\theta$:
\begin{equation}
  \begin{aligned}
    \frac{1}{\sigma_0}
    \frac{d^3\sigma_{e^+e^-}}{dx\,dz\,d\cos\theta}
    &=
    \frac{3}{8}(1+\cos^2\theta)F_T
    +\frac{3}{4}\sin^2\theta\,F_L\, .
  \end{aligned}
\end{equation}
Here $\sigma_0=(4\pi\alpha_e^2 N_c)/(3Q^2)$ is the Born cross section, $\alpha_e=e^2/(4\pi)$ and $N_c$ is the number of colors.
Integration over $\cos\theta$ yields $F_1=F_T+F_L$.
In four dimensions, $F_1$ can be obtained from the $-g^{\mu\nu}$ projection of $W_{\mu\nu}$, multiplied by $x/2$.
QCD factorization gives
\begin{align}
  \label{eq:SFdef}
  F_i
  &=
  \sum_{a,b}
  \int_x^1 \frac{dx_1}{x_1}\,
  D_{H_1/a}(x_1,\mu_1^2)
  \int_z^1 \frac{dz_1}{z_1}\,
  D_{H_2/b}(z_1,\mu_2^2)
  \nonumber\\
  &\quad\times
  \mathcal{C}_{i,ab}
  \left(
    \frac{x}{x_1},
    \frac{z}{z_1},
    \mu_1^2,\mu_2^2,Q^2
  \right)\, ,
  \quad i=T,L\, ,
\end{align}
where the FFs $D_{H_1/a}$ and $D_{H_2/b}$ describe the fragmentation of partons $a,b\in\{q,\bar q,g\}$ into $H_1$ and $H_2$, respectively, at factorization scales $\mu_1$ and $\mu_2$.
The CFs admit an expansion in the strong coupling $a_s=g_s^2/(16\pi^2)$,
\begin{equation}
  \label{eq:as-exp}
  \mathcal{C}_{i,ab}
  =
  \sum_{n=0}^{\infty}
  a_s^n(\mu_R^2)\,
  \mathcal{C}_{i,ab}^{(n)}(\mu_R^2)\, ,
  \qquad i=T,L\, ,
\end{equation}
where $\mu_R$ is the renormalization scale.
The CFs for this observable are known through NLO~\cite{deFlorian:2003cg,Altarelli:1979kv}.
Here we extend the calculation to NNLO.

The computation of the CFs starts from the normalized bare partonic cross sections. 
They receive virtual and real-emission contributions.
At LO, only $\gamma^*\to q\bar q$ contributes.
At NLO, the one-loop correction to this channel and the real-emission process $\gamma^*\to q\bar q g$ enter.
At NNLO, these are supplemented by the two-loop and squared one-loop corrections to $\gamma^*\to q\bar q$ (VV),
the one-loop correction to $\gamma^*\to q\bar q g$ (RV), and the double-real (RR) channels $\gamma^*\to q\bar q gg$ and $\gamma^*\to q\bar q q'\bar q'$, with massless quarks.
\begin{align}
  \label{eq:parton-crs}
  d\hat\sigma_{i,ab}^{(n)}
  &= \frac{\mathcal{P}_i^{\mu\nu}}{\mathcal{N}_{\rm dih}}
  \!\!\!\sum_{\substack{r=0,\ldots,n\\ \ell_1+\ell_2=n-r}}\!\!\!
  \int \frac{d\mathrm{PS}_{ab+r}}{4\pi}
  \!\sum_{\mathrm{sp,col}}\!
  \mathcal{M}^{(\ell_1)}_{ab+r,\,\mu}
  \mathcal{M}^{\dagger\,(\ell_2)}_{ab+r,\,\nu}
  \nonumber\\
  &\quad\times
  \delta\!\left(\frac{x}{x_1}
       -\frac{2p_a\cdot q}{Q^2}\right)
  \delta\!\left(\frac{z}{z_1}
       -\frac{p_a\cdot p_b}{p_a\cdot q}\right)\, ,
\end{align}
where $\mathcal{M}^{(\ell)}_{ab+r,\,\mu}$ is the $\ell$-loop matrix element for $\gamma^*(q)\to a(p_a)+b(p_b)+r$ partons.
Final-state spins and colors are summed over. $d\mathrm{PS}_{ab+r}$ denotes the Lorentz-invariant phase space for the fragmenting partons and the $r$ additional partons in $d=4+\varepsilon$ space-time dimensions~\cite{tHooft:1972tcz,Bollini:1972ui}. 

The partonic projectors are $\mathcal{P}_i^{\mu\nu} =\widetilde P_i^{\mu\nu}/x_1$ ($i=T,L$), with $p_a=P_1/x_1$, $p_b=P_2/z_1$, and partonic variables
\begin{equation}
  \label{eq:scaling-dih}
  x'=\frac{2p_a\cdot q}{Q^2}\, ,
  \qquad
  z'=\frac{p_a\cdot p_b}{p_a\cdot q}\, .
\end{equation}
We normalize the bare cross sections by
\begin{equation}
  \label{eq:normalization}
  \mathcal{N}_{\rm dih}(x',Q^2,\varepsilon)
  =e^2N_c\,x'\,j(Q^2,\varepsilon)\, ,
\end{equation}
where, in $d=4+\varepsilon$ dimensions,
\begin{equation}
  \label{eq:j-normalization}
  j(Q^2,\varepsilon)
  =
  \frac{1}{4\pi} \left(\frac{Q^2}{4\pi}\right)^{1+\varepsilon/2}
  \frac{\Gamma(1+\varepsilon/2)}{\Gamma(2+\varepsilon)}\, .
\end{equation}
At LO, $\mathcal{C}_{T,q\bar q}^{(0)} =\mathcal{C}_{T,\bar q q}^{(0)} =e_q^2\delta(1-x')\delta(1-z')$, while $\mathcal{C}_{L,ab}^{(0)}=0$.
Beyond LO, we regulate ultraviolet (UV) and infrared divergences in $d$ dimensions.
UV poles are removed by renormalizing $a_s$ at $\mu_R$, while the remaining collinear poles associated with the two fragmenting legs are absorbed into the FFs through mass factorization,
\begingroup
\thinmuskip=1mu\medmuskip=2mu\thickmuskip=2mu
\begin{equation}
  \label{eq:massfact}
  d\hat\sigma_{i,ab}(\varepsilon)
  =\sum_{c,d}
  \tilde\Gamma_{a\leftarrow c}(\mu_1^2,\varepsilon)
  \,\tilde\otimes\,
  \mathcal{C}_{i,cd}(\mu_1^2,\mu_2^2,\varepsilon)
  \,\tilde\otimes\,
  \tilde\Gamma_{b\leftarrow d}(\mu_2^2,\varepsilon)\, ,
\end{equation}
\endgroup
where $\tilde\Gamma$ are the time-like AP kernels, containing only $\varepsilon$ poles, and $\tilde\otimes$ denotes convolution in the corresponding scaling variables. 
The kernels are determined by the time-like splitting functions~\cite{Moch:2004pa,Vogt:2004mw,Almasy:2011eq,Chen:2020uvt}, and extraction of the NNLO CFs requires the NLO bare cross sections through sufficiently high positive powers of $\varepsilon$.

Through NNLO, we compute the CFs in Eq.~\eqref{eq:as-exp} for $a,b \in \{q,g\}$, factoring out electric charges $e_q$,
\begin{align}
  \mathcal{C}^{(1)}_{i,q\bar{q}} &=  \mathcal{C}^{(1)}_{i,\bar{q}{q}} =  e_q^2  {C}_{i,q\bar{q}}^{(1)}\, , \!\quad \mathcal{C}^{(1)}_{i,qg} =  \mathcal{C}^{(1)}_{i,\bar{q}g} = e_q^2 {C}_{i,qg}^{(1)} \, , \nonumber\\
  \mathcal{C}^{(1)}_{i,gq} &=  \mathcal{C}^{(1)}_{i,g\bar{q}} = e_q^2 {C}_{i,gq}^{(1)} \, , \\
  \mathcal{C}_{i,qg}^{(2)} &= \mathcal{C}_{i,\bar{q}g}^{(2)} = e_q^2{C}_{i,qg}^{(2)}\,, \!\quad \mathcal{C}_{i,gq}^{(2)} = \mathcal{C}_{i,g\bar{q}}^{(2)} =e_q^2{C}_{i,gq}^{(2)}\, , \nonumber\\
  \mathcal{C}_{i,qq}^{(2)} &= \mathcal{C}_{i,\bar{q}\bar{q}}^{(2)} =e_q^2{C}_{i,qq}^{(2)}\,, \!\quad \mathcal{C}_{i,gg}^{(2)} =  \bigg(\sum_k e_{q_k}^2\bigg) {C}_{i,gg}^{(2)} \nonumber\\
  \mathcal{C}_{i,q\bar q}^{(2)} &= \mathcal{C}_{i,\bar{q} q}^{(2)}= e_q^2 C_{i,q\bar q}^{(2),[1]}+\bigg(\sum_k e_{q_k}^2\bigg)C_{i,q\bar q}^{(2),\mathrm{PS}},\nonumber\\
  \mathcal{C}_{i,q\bar q'}^{(2)} &= \mathcal{C}_{i,\bar{q} q'}^{(2)} =e_q^2 C_{i,q\bar q'}^{(2),[1]}+e_{q'}^2 C_{i,q\bar q'}^{(2),[2]}+e_qe_{q'}C_{i,q\bar q'}^{(2),[3]},\nonumber\\
  \mathcal{C}_{i,qq'}^{(2)} &= \mathcal{C}_{i,\bar{q}\bar{q}'}^{(2)} =e_q^2 C_{i,q\bar q'}^{(2),[1]}+e_{q'}^2 C_{i,q\bar q'}^{(2),[2]}-e_qe_{q'}C_{i,q\bar q'}^{(2),[3]}\,.\nonumber
  \label{eq:flavor-decomposition}
\end{align}
The non-singlet (ns) contribution to $\mathcal{C}_{i,q\bar q}^{(2)}$ is obtained by subtracting the different-flavour contributions from gluon splitting, in which one of the produced quarks is tagged:
\begin{align}
  C_{i,q\bar q}^{(2),\mathrm{ns}} &= C_{i,q\bar q}^{(2),[1]} - C_{i,q\bar q'}^{(2),[1]} - C_{i,q\bar q'}^{(2),[2]} - C_{i,q\bar q'}^{(2),[3]}.
\end{align}
Mixed-charge contributions therefore arise already at $\mathcal O(\alpha_s^2)$.
This agrees with~\cite{Chen:2026DiH}.

\begin{figure*}[th!]
\centering
\includegraphics[width=1.0\linewidth]{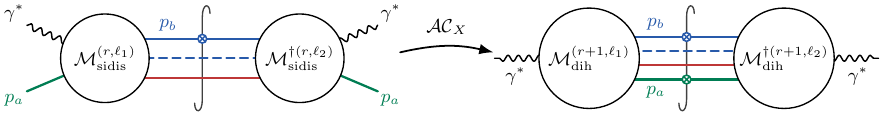}
\caption{
Schematic illustration of the crossing from SIDIS to di-hadron production.
The crossing is applied to the squared $\ell$-loop matrix elements $\mathcal{M}^{(r,\ell)}$ with $r$ final-state partons, integrated over phase space. 
The crossed parton $p_a$ is shown in green, while $\otimes$ marks tagged final-state partons.
At NNLO, the VV part contains no untagged partons, the RV part contains one (blue dashed), and the RR part contains two (blue dashed and red solid).
}
\label{fig:ACx}
\end{figure*}
Crossing symmetry relates results for different scattering processes through analytic continuation, such as space-like and time-like CFs and splitting functions in DIS and SIA~\cite{Mitov:2006ic,Mitov:2006wy,Moch:2007tx,Chen:2020uvt,He:2025hin,Blumlein:2000DLY}. 
It has also been used in threshold resummation for Drell-Yan, SIDIS and di-hadron production~\cite{Sterman:2006Crossed,Abele:2021nyo,Forte_2026}.
Here, we apply crossing directly to the CFs differential in $x'$ and $z'$. 
We start from the partonic SIDIS process $\gamma^*(q)+a(p_a)\to b(p_b)+X$, where $a$ is the incoming and $b$ the fragmenting parton~\cite{Goyal:2023zdi}, see Fig.~\ref{fig:ACx}.
We use the space-like convention $Q_{\rm sidis}^2=-q^2>0$ and the partonic scaling variables
\begin{equation}
  x'_{\rm sidis}=\frac{Q_{\rm sidis}^2}{2p_a\cdot q}\, ,
  \qquad
  z'_{\rm sidis}=\frac{p_a\cdot p_b}{p_a\cdot q}\, .
\end{equation}
Crossing the incoming parton $a$ into the final state turns the SIDIS process into $\gamma^*(q)\to\bar a(p_a)+b(p_b)+X$ describing di-hadron production.
In the time-like channel, $Q_{\rm dih}^2=q^2>0$, and the scaling variables in Eq.~\eqref{eq:scaling-dih} are denoted as $x'_{\rm dih}$, $z'_{\rm dih}$ in the following.
Thus, the crossing amounts to the mapping
\begin{equation}
  (x'_{\rm sidis},z'_{\rm sidis},Q_{\rm sidis}^2)
  \longrightarrow
  \left(\frac{1}{x'_{\rm dih}},z'_{\rm dih},-Q_{\rm dih}^2\right)\, .
\end{equation}
Analytic continuation maps the SIDIS contributions into the di-hadron physical region. We denote it by $\mathcal{AC}_{\scriptscriptstyle X}$ and implement it through
\begin{equation}
  x'_{\rm sidis}\to\frac{1}{x'_{\rm dih}+i0^+}\, ,
  \qquad
  Q_{\rm sidis}^2\to-(Q_{\rm dih}^2+i0^+)\, .
\end{equation}
The relevant mappings are:
\begin{align}
  \mathcal{AC}_{\scriptscriptstyle X}[1-x'_{\rm sidis}]
  &=e^{i\pi}\frac{1-x'_{\rm dih}}{x'_{\rm dih}}\, ,
  \,\,\,\,
  \mathcal{AC}_{\scriptscriptstyle X}[Q_{\rm sidis}^2]
  =e^{-i\pi}Q_{\rm dih}^2\, ,
  \nonumber\\
  \mathcal{AC}_{\scriptscriptstyle X}[1-z'_{\rm sidis}]
  &=1-z'_{\rm dih}\, .
\end{align}
The phase-space mapping follows from crossing the same incoming parton. 
The SIDIS phase-space measure factorizes into a kinematic prefactor and a dimensionless measure whose integration boundaries are independent of the external kinematics~\cite{Forte_2026}.
Consequently, the di-hadron phase space is obtained by analytically continuing the SIDIS measure and including the Jacobian associated with the phase-space integration over the crossed momentum $p_a$:
\begin{equation}
  \mathrm{PS}_{n+1}^{\rm dih}
  =J\,\mathcal{AC}_{\scriptscriptstyle X}
  \left[\mathrm{PS}_{n}^{\rm sidis}\right]\, .
\end{equation}
The constraint $\delta(x'_{\rm dih}-2p_a\cdot q/Q_{\rm dih}^2)$ on the additional integration gives
\begin{equation}
  J=j(Q_{\rm dih}^2,\varepsilon)
  (x'_{\rm dih})^{1+\varepsilon},
\end{equation}
where $j$ is defined in Eq.~(\ref{eq:j-normalization}).
Since this factor is purely kinematic and independent of the final-state multiplicity, the same Jacobian applies at every perturbative order.

We apply this continuation to the products of amplitudes and their complex conjugates at fixed final-state multiplicity and loop orders $\ell_1,\ell_2$, respectively, thereby obtaining the bare di-hadron partonic cross sections in Eq.~\eqref{eq:parton-crs} from the corresponding SIDIS contributions to the VV, RV, and RR channels,
\begin{equation}
  \label{eq-cross-cs}
  \mathcal{N}_{\rm dih}\,
  d\hat{\sigma}_{i,\bar a b}^{{\rm dih},(r+1,\ell_1,\ell_2)}
  =
  K_{i,a}J\,
  \mathcal{AC}_{\scriptscriptstyle X}
  \left[d\hat{\sigma}_{i,ab}^{{\rm sidis},(r,\ell_1,\ell_2)}\right]\, ,
\end{equation}
where $r$ counts the additional final-state partons, beyond the tagged partons $a$, $b$.
The factor $K_{i,a}=P_iS_a$ accounts for crossing statistics and projector conversion, with
\begin{equation}
  S_q=S_{\bar q}=-2N_c\, , \,\,\,
  S_g=(N_c^2-1)(d-2)\, , 
\end{equation}
and $P_T= x'/2$, $P_L=-x'/4$.
Subtleties encountered in SIDIS, where factors such as $(z'_{\rm sidis}-x'_{\rm sidis})$ change sign within the physical phase space, generate spurious singularities and require a separate treatment of different kinematic regions~\cite{Goyal:2024emo,Haug:2025ava}, are absent in the di-hadron case. Consequently, CFs for the latter need no additional theta functions.

We obtain the new di-hadron CFs through NNLO using our novel crossing method and independently validate them through a direct calculation of the master integrals and full partonic cross sections. The two approaches yield identical analytical results, providing a strong independent validation of both the NNLO CFs and, most importantly, the new crossing method.

Their threshold limits $x',z'\to 1$ serve as a consistency check. They describe back-to-back configurations in which unobserved radiation is either soft or collinear to a tagged parton, and provide the fixed-order ingredients for resummation. These limits can be related to SIDIS~\cite{Goyal:2025bzf,Forte_2026} and fixed-rapidity Drell-Yan~\cite{Ravindran:2006bu,Ravindran:2007sv,Ahmed:2014uya,DeRos:2026bcv}. In contrast, the limit $x',z'\to 0$ is specific to di-hadron production and admits distinct asymptotic expansions depending on the scaling of $z'/x'$.

As a further check, using the momentum sum rule for the FFs, we recover the SIA CFs through
\begin{equation}
  C_{i,a}^{\rm SIA}(x')=\sum_b\int_0^1 dz'\,z'\,C_{i,ab}(x',z')\, .
\end{equation}
With the help of \texttt{PolyLogTools}~\cite{Duhr:2019tlz}, we find an exact cancellation of the $\mu_2$ dependence and, for $\mu_1^2=Q^2$, complete agreement with the known SIA results through NNLO~\cite{Rijken:1996ns,Mitov:2006wy}.
A further weighted integration over $x'$, followed by summation over partonic channels, reproduces the fully inclusive transverse and longitudinal cross sections, with the remaining factorization-scale dependence on $\mu_1$ cancelling exactly.

As a final independent check, we analytically integrate the angular-correlation CFs of~\cite{Ju_2025}, expressed in terms of the energy fractions $x_{1,2}^{\rm ang}=2E_{a,b}/Q$ and the angular variable $z_{\rm ang}=(1-\cos\theta_{12})/2$, using the mapping $x'=x_1^{\rm ang}$ and $z'=x_2^{\rm ang}z_{\rm ang}$.
Since their calculation excludes back-to-back configurations, we restrict the comparison to $0<x',z'<1$, where delta-function contributions are absent and plus distributions reduce to ordinary functions.
We find exact agreement with our $C_{T,ab}+C_{L,ab}$ NNLO results for all available channels and color structures, except for the $C_F^2$ contributions in the $q\bar q$, $qg$, $gq$, and $gg$ channels, for which non-integrable angular endpoint terms remain unresolved.
The mixed-charge contributions proportional to $e_qe_{q'}$ in Eq.~\eqref{eq:flavor-decomposition} are absent in~\cite{Ju_2025} and thus cannot be compared.
Their absence cannot be justified based on Furry's theorem: tagged final-state momenta distinguish the two quark-line orientations, preventing the cancellation seen in SIA.

A direct comparison of our NNLO CFs in $x'$ and $z'$ with the results of~\cite{Chen:2026DiH} is not feasible, as they employ a different set of kinematic invariants, see Eq.~\eqref{eq:AEMP}.

\begin{figure*}
\centering
\includegraphics[width=0.45\linewidth,page=1]{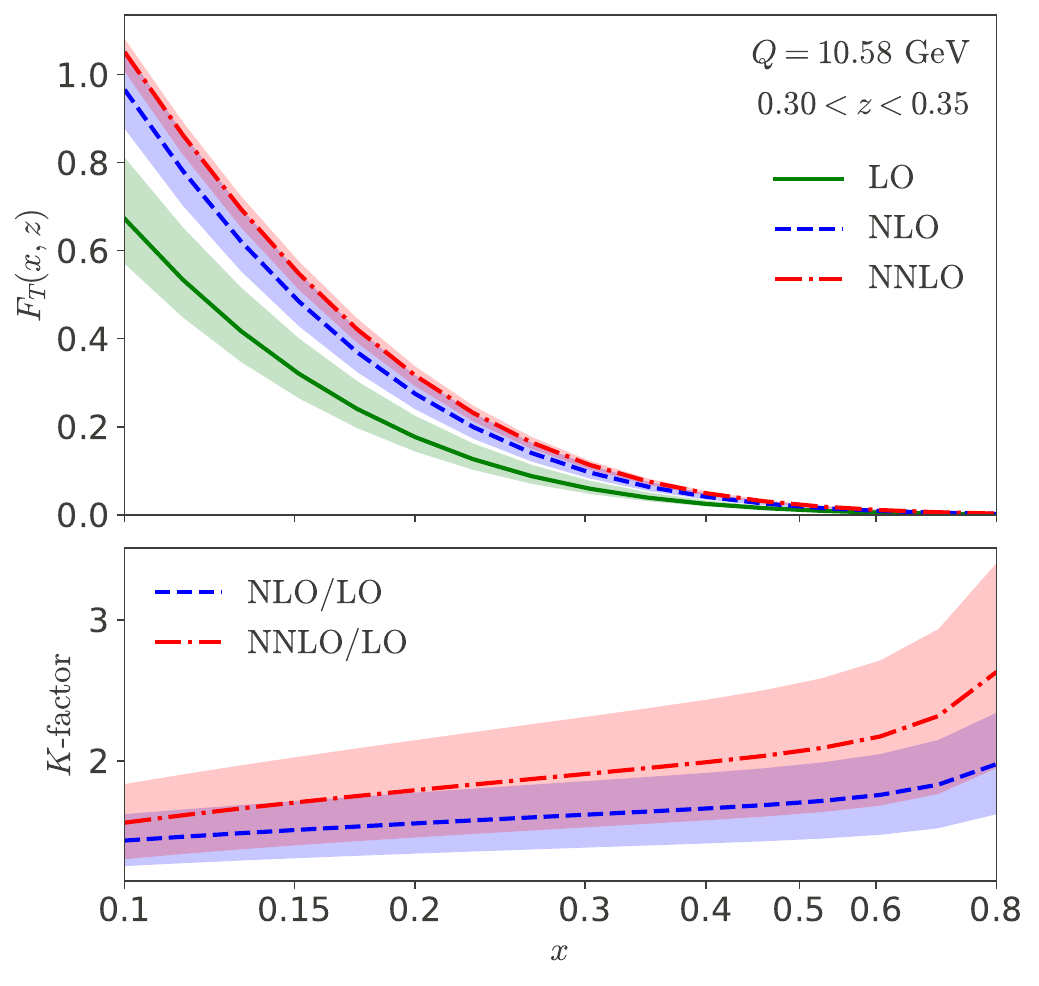}\hfill
\includegraphics[width=0.45\linewidth,page=3]{images/FT_FL_NPC23_pub.pdf}
\vspace*{-3mm}
\caption{$F_T$ and $F_L$ for $e^+e^-\to\pi^+\pi^-X$ at $Q=10.58\,\mathrm{GeV}$, using the NPC23 NNLO FFs and associated $\alpha_s$, as function of $x$.
Shaded bands show the scale variations described in the text.
}
\label{fig:SFs}
\end{figure*}
\begin{figure*}
\centering
\includegraphics[width=0.9\linewidth,page=1]{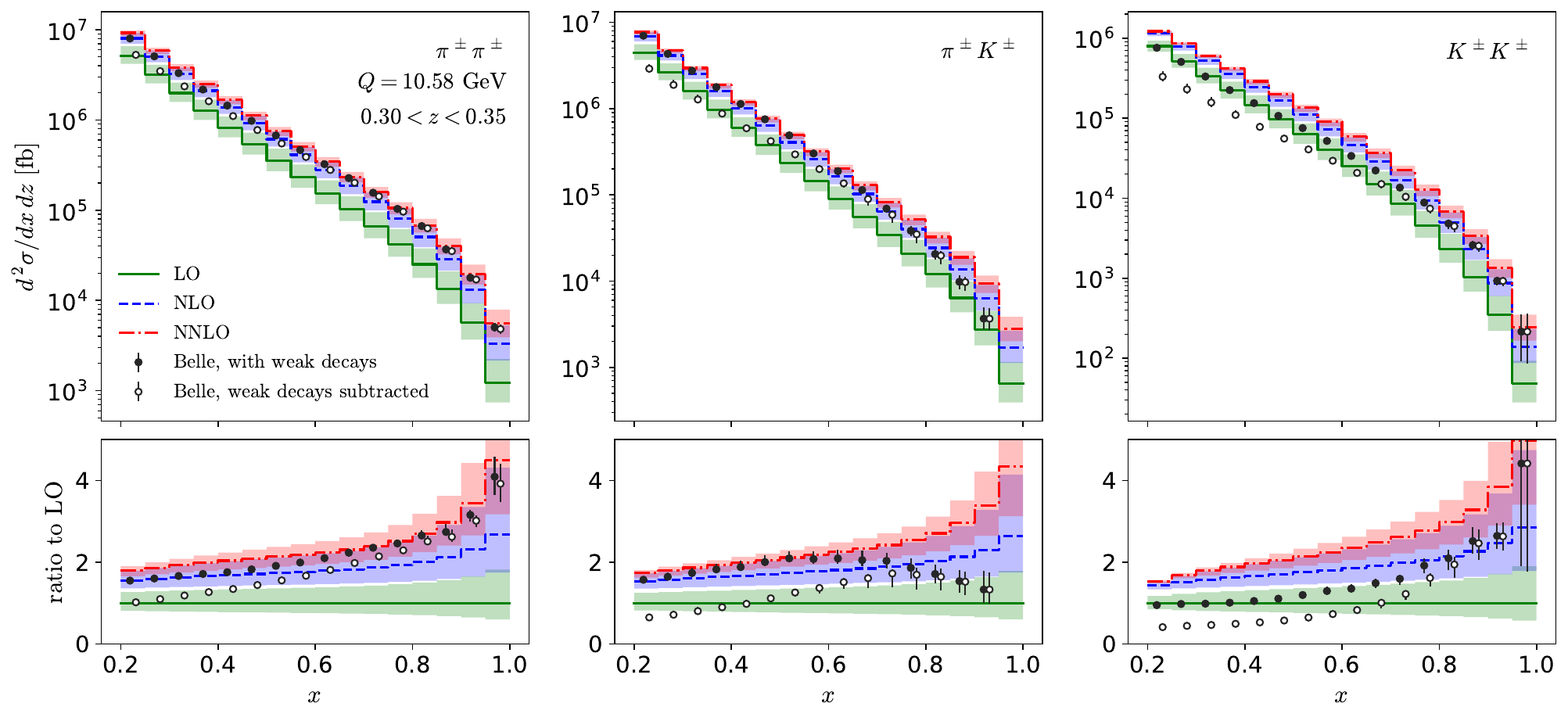}
\vspace*{-3mm}
\caption{
Belle same-sign di-hadron cross sections for $e^+e^-\to\pi^\pm\pi^\pm X$, $\pi^\pm K^\pm X$, and $K^\pm K^\pm X$, compared with the NNLO predictions using the NPC23 FFs, as function of $x$.
Shaded bands again indicate the scale variations.
}
\label{fig:Belle}
\end{figure*}

As an illustration we study the NNLO corrections to the transverse and longitudinal SFs, $F_T$ and $F_L$, for $e^+e^-\to\pi^+\pi^-X$ at $Q=10.58\,\mathrm{GeV}$, using Eq.~\eqref{eq:SFdef} with five active quark flavors. 
The Belle cuts $x,z\geq0.2$ imply $M_{12}\gtrsim2.12\,\mathrm{GeV}$ and $\theta_{12}\gtrsim53^\circ$, excluding nearly collinear configurations without an explicit hemisphere requirement \cite{Belle:2020AEMP}.
We use the NPC23 NNLO FFs \cite{Gao:NPC23NNLO2025} and their associated $\alpha_s$, accessed through LHAPDF6~\cite{Buckley:2014ana}, keeping these inputs fixed at all perturbative orders to isolate the impact of the CFs.
Figure~\ref{fig:SFs} shows $F_T$ and $F_L$ as functions of $x$, integrated over $z$ in the indicated bin.
We use $\mu_1=\mu_2=\mu_R=Q$ as central scales and the standard variations of $\mu_1=\mu_2$ and $\mu_R$ in $[Q/2,2Q]$.
The lower panels show ratios NLO/LO and NNLO/LO for $F_T$, and NNLO/NLO for $F_L$ (zero at LO), with scale variations applied to the numerator only.
For $F_T$, the NNLO corrections enhance NLO by $9\%\ldots33\%$, compared with $44\%\ldots98\%$ at NLO, indicating improved convergence.
Scale variations decrease from $\pm21\%\ldots\pm49\%$ at LO to $\pm5\%\ldots\pm17\%$ at NNLO. 
For $F_L$, NNLO corrections are larger, at $108\%\ldots184\%$, while scale variations decrease from $\pm51\%\ldots\pm88\%$ at NLO to $\pm37\%\ldots\pm67\%$ at NNLO.
This highlights the importance of NNLO corrections, particularly for $F_L$, and the limited reliability of scale variation as an uncertainty estimate.

We further compare our NNLO predictions with the Belle same-sign cross-section data for $e^+e^-\to\pi^\pm\pi^\pm X$, $\pi^\pm K^\pm X$, and $K^\pm K^\pm X$~\cite{Belle:2020AEMP}; see Fig.~\ref{fig:Belle}.
We use a zero-mass five-flavor scheme, set $e_b=0$ for bottom quarks, 
and $\alpha_{\rm em}(Q)\approx1/131.05$, obtained by one-loop running from $\alpha_{\rm em}(M_Z)=1/128$. 
The comparison includes data with and without weak-decay contributions, as their treatment may affect how much they are absorbed into fitted FFs.
As before, $x$ is varied while $z$ is integrated over an experimental bin, and the scales are  varied as prescribed above.
Overall, we find good agreement with the data, especially for $\pi^\pm\pi^\pm$ and $\pi^\pm K^\pm$ production at intermediate scaling variables, where the NNLO predictions mostly overlap with the measurements within the quoted uncertainties.
The agreement is generally better for data including weak decays, suggesting that their effects may be partly absorbed into the NPC23 FFs. 
For those data, we find no systematic small-$x$ discrepancy suggesting additional DiFF effects. 
The AEMP mapping \eqref{eq:AEMP} places these regions near $z\to0$, outside our range, while the Belle cuts on $M_{12}$ exclude leading-power DiFF contributions. 
For $x \to 1$, the agreement deteriorates, possibly reflecting the onset of threshold effects and limitations of fixed-order perturbative QCD.
For $K^\pm K^\pm$ data, the NNLO corrections capture the overall trend relative to LO, but sizeable discrepancies remain beyond the quoted scale and experimental uncertainties.
Due to the $M_{12}$ cut, the excess in $K^\pm K^\pm$ cannot be attributed to DiFFs.

In summary, we have presented the complete NNLO QCD corrections
to di-hadron production in $e^+e^-$ annihilation, providing the
first separate predictions for $F_T$ and $F_L$.
Our calculation employs two complementary approaches, leading to independent validations:
a direct computation and a crossing method that derives the di-hadron CFs from SIDIS results, accounting for the non-trivial mapping of the matrix elements and phase space, including its associated Jacobian.
Our crossing framework systematically links higher-order perturbative results across $e^+e^-$, $ep$ and and Drell--Yan $pp$ processes, enabling NNLO predictions for a broader range of differential observables.

The use of the AEMP scaling variables, complementary to the choice in~\cite{Chen:2026DiH}, enables us to directly compare our results with readily available experimental data.
Our predictions show good agreement with Belle $\pi$ and $K$ data, while the NNLO corrections substantially reduce scale
uncertainties, particularly for $F_T$.
These results demonstrate the potential of di-hadron data to provide valuable constraints in global FF analyses, complementary to single-hadron data.

\begin{acknowledgments}
\emph{Acknowledgements:}
We thank Amlan Chakraborty, Adam Kardos, and Roman N. Lee for discussions. Ancillary files with the results are available from \url{http://arXiv.org} and from the authors upon request.

The work of SG is supported in part by the U.S. Department of Energy under grant DE-SC0010102.
SM acknowledges the ERC Advanced Grant 101095857 {\it Conformal-EIC}.
VP is partially supported by the Spanish Government and ERDF/EU - 
Agencia Estatal de Investigaci\'on (MCIU/AEI/10.13039/501100011033), 
Grant No. EUR2025-164820.
\end{acknowledgments}

\providecommand{\href}[2]{#2}\begingroup\raggedright\endgroup

\appendix
\renewcommand{\theequation}{A.\arabic{equation}}
\setcounter{equation}{0}
\renewcommand{\thefigure}{A.\arabic{figure}}
\setcounter{figure}{0}
\renewcommand{\thetable}{A.\arabic{table}}
\setcounter{table}{0}

\label{sec:sup_mat}
\section{Supplemental material}

\paragraph{Normalization of the bare CFs.} In four dimensions, comparison of the projected partonic cross sections with the angular distribution in the main text yields
\begin{equation}
\mathcal{N}_{\rm dih}(x',Q^2,0)=x'\frac{e^2N_cQ^2}{16\pi^2}.
\end{equation}
To extend this normalization to $d$ dimensions, we consider the Born matrix element with unit quark charge, contracted with the transverse partonic projector,
\begin{equation}
P_T^{\mu\nu}\sum_{\rm sp,col}|\mathcal{M}_{q\bar q}^{(0)}|_{\mu\nu}^2=2x'e^2N_cQ^2.
\end{equation}
Denoting the integrated two-body phase space by $\Phi_2^{(d)}$, we choose
\begin{equation}
\mathcal{N}_{\rm dih}=\frac{2x'e^2N_cQ^2}{4\pi}\Phi_2^{(d)}=e^2N_cx'j(Q^2,\varepsilon),
\end{equation}
where $j=Q^2\Phi_2^{(d)}/(2\pi)$.

\paragraph{Amplitudes and IBP reduction.} We generate the Feynman diagrams for all subprocesses with \texttt{QGRAF}~\cite{Nogueira:1991ex}. Using in-house \texttt{FORM} routines~\cite{Kuipers:2012rf,Ruijl:2017dtg}, we apply the Feynman rules and perform the Dirac algebra, Lorentz contractions and color simplifications. The VV, RV and RR contributions involve two-, three- and four-body phase-space integrals, respectively. Using reverse unitarity~\cite{Anastasiou:2002yz,Anastasiou:2003gr,Anastasiou:2012kq}, we express both the on-shell and the kinematic constraint delta functions in Eq.~(\ref{eq:parton-crs}) as cut propagators. The resulting loop integrals are reduced using integration-by-parts (IBP) identities~\cite{Chetyrkin:1981qh,Laporta:2001dd} implemented in \textsc{LiteRed}~\cite{Lee:2013mka}, yielding 4 master integrals (MIs) for VV, 7 for RV and 20 for RR. The MIs are evaluated using differential equations (DEs) in $x'$ and $z'$~\cite{Kotikov:1990kg,Remiddi:1997ny,Argeri:2007up,Henn:2013pwa,Ablinger:2015tua}, derived with \textsc{LiteRed}.

\paragraph{Master integrals from differential equations.}
After factoring out the $Q^2$ dependence by dimensional analysis, the MIs depend on $x'$, $z'$ and $\varepsilon$. For the RR contribution, we collect the 20 MIs into a vector $\vec{I}(x',z',\varepsilon)$ satisfying the system of differential equations
\begin{equation}
\label{eq:DE-start}
\partial_{\xi}\vec{I}=\mathbf{M}_{\xi}(x',z',\varepsilon)\vec{I}, \qquad \xi\in\{x',z'\},
\end{equation}
where $\mathbf{M}_{\xi}$ are $20\times20$ matrices with rational entries. The integrability condition $\partial_{z'}\mathbf{M}_{x'}-\partial_{x'}\mathbf{M}_{z'}+[\mathbf{M}_{x'},\mathbf{M}_{z'}]=0$ provides a consistency check of the IBP reduction. Following Ref.~\cite{Henn:2013pwa}, we transform to a canonical basis $\vec{J}=\mathbf{T}\vec{I}$ satisfying
\begin{equation}
\label{eq:canonical}
\partial_{\xi}\vec{J}=\varepsilon\,\widetilde{\mathbf{M}}_{\xi}(x',z')\vec{J}, \qquad \xi\in\{x',z'\},
\end{equation}
with
\begin{equation}
\varepsilon\,\widetilde{\mathbf{M}}_{\xi}=\mathbf{T}\mathbf{M}_{\xi}\mathbf{T}^{-1}-\mathbf{T}\partial_{\xi}\mathbf{T}^{-1}.
\end{equation}
The letters of the canonical system are drawn from $\{x',z',1-x',1+x',1-z',x'+z',1-x'z',1+x'z',(1+x')^2-4x'z',x'(1-z')^2+4z'\}$ and the four square roots $\sqrt{x'}$, $\sqrt{z'}$, $\sqrt{(1+x')^2-4x'z'}$ and $\sqrt{x'(1-z')^2+4z'}$. The latter two do not appear simultaneously in individual iterated integrals, facilitating their rationalization by suitable variable transformations.

The solution of Eq.~(\ref{eq:canonical}) is expressed as a path-ordered exponential,
\begin{equation}
\label{eq:pexp}
\vec{J}(x',z',\varepsilon)=\mathbb{P}\exp\!\left[\varepsilon\int_{\gamma}\left(\widetilde{\mathbf{M}}_{x'}dx'+\widetilde{\mathbf{M}}_{z'}dz'\right)\right]\vec{J}_0(\varepsilon),
\end{equation}
with integration path $\gamma:(0,0)\to(x',0)\to(x',z')$. Expanding in $\varepsilon$ and rationalizing the square roots yields generalized polylogarithms (GPLs)~\cite{Goncharov:1998kja,Goncharov:2001iea} suitable for numerical evaluation.

The boundary constants $\vec{J}_0$ are fixed by matching to the MIs evaluated at the threshold $(x',z')=(1,1)$ using parametric representations of the phase space~\cite{Anastasiou:2003gr,Asatrian:2006ph,Gehrmann-DeRidder:2003pne,Rijken:1996ns}. We employ two parametrizations, based respectively on decay kinematics~\cite{Asatrian:2006ph} and the four-body phase space in the virtual-photon rest frame~\cite{Rijken:1996ns}. The original MIs are recovered through $\vec{I}=\mathbf{T}^{-1}\vec{J}$. As in SIDIS, we obtain two additional relations among the MIs, cf.~Eq.~(14) of Ref.~\cite{Ahmed:2024owh}. Combining the MIs with the rational coefficients from the IBP reduction yields the partonic cross sections in Eq.~(\ref{eq:parton-crs}).

\paragraph{Analytic structure and distributions.}
The phase-space and loop integrals generate factors $(1-x')^{a\varepsilon}$ and $(1-z')^{b\varepsilon}$, which multiply inverse powers of $(1-x')$ and $(1-z')$ arising from the IBP reduction and the squared matrix elements. The resulting singular terms $(1-w)^{-1+n\varepsilon}$, with $w=x',z'$, must be expanded in distributions before the collinear poles can be cancelled against the AP kernels in Eq.~(\ref{eq:massfact}). This is achieved through the expansion
\begin{equation}
(1-w)^{-1+n\varepsilon}=\frac{\delta(1-w)}{n\varepsilon}+\sum_{k=0}^{\infty}\frac{(n\varepsilon)^k}{k!}\mathcal{D}_k(w),
\end{equation}
where $\mathcal{D}_k(w)=[\log^k(1-w)/(1-w)]_+$ denote the usual plus distributions, defined by their action on a sufficiently smooth test function $f(w)$,
\begin{equation}
\label{eq:plus}
\int_0^1 dw\,\mathcal{D}_k(w)f(w)=\int_0^1 dw\,\frac{\log^k(1-w)}{1-w}\big[f(w)-f(1)\big].
\end{equation}
The factor $1/(n\varepsilon)$ multiplying $\delta(1-w)$ represents a soft-collinear pole, while the $\mathcal{D}_k(w)$ are finite distributions.

After UV renormalization, the double poles at NLO cancel between the virtual and real contributions, while at NNLO the leading $1/\varepsilon^4$ and $1/\varepsilon^3$ poles cancel among VV, RV and RR. The remaining collinear poles cancel against the AP kernels in Eq.~(\ref{eq:massfact}).

The finite transverse $\overline{\rm MS}$ CFs have the form
\begin{align}
\label{eq:CFsvnsv}
\mathcal{C}_{T,ab}&=\sum_r C^r_{ab}\,h_r(x',z')+\sum_\beta\Big(C^\beta_{ab,x'}(x')\,Z_\beta(z')\nonumber\\
&\quad+C^\beta_{ab,z'}(z')\,X_\beta(x')\Big)+R_{ab}(x',z').
\end{align}
The soft-plus-virtual (SV) terms $h_r$ contain the double distributions $h_{\delta_{x'}\delta_{z'}}=\delta(1-x')\delta(1-z')$, $h_{\delta_{x'}j}=\delta(1-x')\mathcal{D}_j(z')$, $h_{j\delta_{z'}}=\mathcal{D}_j(x')\delta(1-z')$ and $h_{jk}=\mathcal{D}_j(x')\mathcal{D}_k(z')$. The partial-SV (pSV) terms contain single distributions, $Z_\delta(z')=\delta(1-z')$, $Z_j(z')=\mathcal{D}_j(z')$, $X_\delta(x')=\delta(1-x')$ and $X_j(x')=\mathcal{D}_j(x')$, while $R_{ab}$ contains the regular terms. The longitudinal CFs are free of nonintegrable threshold singularities as $x'\to1$ or $z'\to1$, since their leading two-jet contribution vanishes, although integrable threshold logarithms may remain.

The final CFs are expressed in terms of logarithms, classical dilogarithms and trilogarithms, inverse tangents and inverse tangent integrals, with algebraic prefactors and transcendental constants. Defining $R_1=\sqrt{(1+x')^2-4x'z'}$ and $R_2=\sqrt{(1-z')^2+4z'/x'}$, the logarithm arguments are drawn from
\begin{equation}
\begin{aligned}
\mathcal{A}_{\log}=\bigl\lbrace &2,x',z',1\pm x',1\pm z',x'+z',1\pm x'z',\\
&1-x'+x'z',1+x'+R_1,1\pm z'+R_2\bigr\rbrace.
\end{aligned}
\end{equation}
The dilogarithm arguments belong to the set
\begin{equation}
\begin{aligned}
\mathcal{A}_2=\biggl\lbrace &\pm x',\pm z',1-x',1-z',\pm x'z',-z'/x',x'(1-z'),\\
&\tfrac{1-x'-R_1}{2},\tfrac{x'-1+R_1}{2x'},\tfrac{z'-1-R_2}{2z'},\tfrac{1+z'-R_2}{2z'}\biggr\rbrace.
\end{aligned}
\end{equation}
The trilogarithms involve exclusively single-variable rational arguments,
\begin{equation}
\begin{aligned}
\mathcal{A}_3=\bigl\lbrace &x',\pm z',1-x',1-z',1-x'^2,1-z'^2,\\
&\tfrac{1}{1+x'},\tfrac{1}{1+z'}\bigr\rbrace.
\end{aligned}
\end{equation}
Finally, both the inverse tangents and the inverse tangent integrals, defined as $\mathrm{Ti}_2(u)=\int_0^u dt\,\arctan(t)/t$, have arguments $\sqrt{x'z'}$ and $\sqrt{z'/x'}$. All these functions are real-valued throughout the interior of the physical region $0<x',z'<1$.

\paragraph{Large and small limits.}
Momentum conservation and the definitions of the partonic scaling variables imply
\begin{align}
&(p_b+k)^2=Q^2(1-x'), \quad 2p_a\cdot k=Q^2x'(1-z'),\nonumber\\
&0\leq k^2\leq Q^2(1-x')(1-z'),
\end{align}
where $k=q-p_a-p_b$ denotes the total momentum of the unobserved radiation. These relations identify three threshold configurations: the double-soft limit $(x',z')\to(1,1)$, in which all unobserved radiation becomes soft, and the two single-soft limits $x'\to1$ ($z'\to1$), in which non-soft radiation is constrained to be collinear to $p_b$ ($p_a$). All three limits correspond to back-to-back configurations of the identified hadrons, $\theta_{12}\to\pi$.

These configurations have the same soft and collinear structure as in SIDIS~\cite{Goyal:2025bzf,Forte_2026} and Drell-Yan production at fixed rapidity~\cite{Ravindran:2006bu,Ravindran:2007sv,Ahmed:2014uya,DeRos:2026bcv}, suggesting that the corresponding threshold resummation formalism extends to di-hadron production. The soft scale $\Lambda^2=Q^2(1-x')(1-z')$ follows directly from crossing its SIDIS counterpart and exhibits the same threshold scaling as in DY. We compute all three threshold limits through NNLO in $(x',z')$-space for all partonic channels, providing the fixed-order ingredients for NNLL resummation and retaining logarithmically enhanced contributions that are power-suppressed in Mellin space.

We also compute all small-variable limits through NNLO for all partonic channels. Unlike the double-soft limit, the double-small limit $(x',z')\to(0,0)$ requires distinct asymptotic expansions depending on the relative scaling of the two variables: $z'/x'\to0$, $z'/x'\to\rho$ ($0<\rho<\infty$), or $z'/x'\to\infty$. The small-$z'$ limit may provide useful input for a future extension of our results including DiFF contributions.

\paragraph{Comparison with dihadron angular correlations.}  The angular-correlation CFs of~\cite{Ju_2025} are expressed in terms of the variables $x_{1,2}^{\rm ang}$ and $z_{\rm ang}$.
For brevity, we denote these variables in this section by $u$, $v$ and $\omega$, respectively.
The corresponding contribution to our CFs is obtained through the projection
\begin{align}
  \mathscr{P}[C_{ab}^{\rm ang}](x',z') &= \int dv\,d\omega\,\delta(z'-v\omega)\,C_{ab}^{\rm ang}(x',v,\omega)\nonumber\\
  &= \int_{z'}^{1-x'+x'z'}\frac{dv}{v}\,C_{ab}^{\rm ang}\left(x',v,\frac{z'}{v}\right).
\end{align}
The integration boundaries follow from $\omega\leq 1$ and the positivity of the invariant mass of the unobserved radiation,
\begin{equation}
  m_X^2=\frac{k^2}{Q^2}=1-u-v+uv\omega\geq 0.
\end{equation}
The Jacobian $1/v$ follows directly from the constraint $\delta(z'-v\omega)$.

The comparison is performed in the interior $0<x',z'<1$, where our endpoint distributions reduce to
\begin{equation}
  \delta(1-w)=0,\qquad \mathcal{D}_n(w)=\frac{\ln^n(1-w)}{1-w},\quad w=x',z'.
\end{equation}
The distributions in $m_X^2$ appearing in~\cite{Ju_2025} are instead retained and integrated with their corresponding distributional prescriptions.

A separate treatment is required for the angular endpoint $\omega=1$.
For three-parton final states, $m_X^2=0$ implies
\begin{equation}
  1-\omega=\frac{(1-x')(1-z')}{1-x'+x'z'},
\end{equation}
so that this endpoint cannot be reached in the interior of our scaling-variable domain.
For four-parton final states, however, $\omega=1$ can also be reached at $0<x',z'<1$, corresponding to
\begin{equation}
  m_X^2=(1-x')(1-z').
\end{equation}
Consequently, angular endpoint singularities can contribute to the ordinary part of our double-differential CFs.

To isolate the genuinely nonintegrable contributions, we expand the sum of potentially singular ordinary terms around $h=1-\omega=0$, after substituting the physical expression for $m_X^2$.
We decompose this sum as
\begin{equation}
  S_{ab}=S_{ab}^{\rm sing}+S_{ab}^{\rm int},
\end{equation}
where $S_{ab}^{\rm sing}$ contains the terms $h^p\ln^k h$ with $p\leq -1$, while $S_{ab}^{\rm int}$ contains the remaining integrable terms.
Only $S_{ab}^{\rm sing}$ is excluded from the projection.

After integration and reduction to a common polylogarithmic basis, we find exact agreement with our $C_{T,ab}+C_{L,ab}$ results for all comparable contributions at NLO.
At NNLO, the remaining differences are confined to the $C_F^2$ color structure of the $q\bar q$, $qg$, $gq$ and $gg$ channels.
These are precisely the channels and color structures for which the nonintegrable angular principal part has been excluded.
A complete distributional treatment of the angular endpoint is required to establish whether it accounts for the entire remaining difference.

\end{document}